%% file: main.tex
\documentclass[conference]{IEEEtran}

\usepackage{cite}

\usepackage{amsmath}
\usepackage{amsfonts}
\usepackage{amssymb}
\usepackage{mathtools}
\usepackage[pdftex]{graphicx}
\usepackage{booktabs}
\usepackage{array}
\usepackage{multirow}
\usepackage{float}
\usepackage[table]{xcolor}
\usepackage{url}

\usepackage{tikz}
\usetikzlibrary{shapes.geometric, arrows.meta, positioning, calc, shadows.blur}
\usepackage{pgfplots}
\pgfplotsset{compat=1.18}

\makeatletter
\def\thesubsubsectiondis{$\scriptstyle\bullet$}
\makeatother

\begin{document}

\title{Lightweight Audio Deepfake Detection\\ with Robust Cross-Dataset Generalization}

\author{
        Wei-Chieh Peng,
        Ming-Feng Tsai,
        
        Chun-I~Fan,~\IEEEmembership{Senior Member,~IEEE,}
        Tomohiro Morikawa\textsuperscript{*}
\thanks{

Wei-Chieh Peng is with the Department of Computer Science and Engineering, National Sun Yat-sen University, Kaohsiung 804, Taiwan
(E-mail: bensonp001011@gmail.com)

Ming-Feng Tsai is with the Department of Computer Science and Engineering and the Security Research Center, National Sun Yat-sen University, Kaohsiung 804, Taiwan.
(E-mail: parktasi@gmail.com).

Chun-I Fan is with the Department of Computer Science and Engineering, the Information Security Research Center, and the Intelligent Electronic Commerce Research Center, National Sun Yat-sen University, Kaohsiung 804, Taiwan.
(E-mail: cifan@mail.cse.nsysu.edu.tw)

Tomohiro Morikawa is with the University of Hyogo, Kobe, Japan (E-mail: morikawa@gsis.u-hyogo.ac.jp).

\textsuperscript{*}Corresponding author.}
}

\IEEEoverridecommandlockouts
\makeatletter\def\@IEEEpubidpullup{6.5\baselineskip}\makeatother

\maketitle

\begin{abstract}
Audio deepfake detectors achieve strong results on standard benchmarks such as ASVspoof 2019, yet degrade substantially on data from unseen sources, recording conditions, and generation methods. This cross-dataset generalization gap, together with the memory budgets of edge devices, remains a major obstacle to practical deployment. This paper presents a lightweight detection system that combines three architecturally complementary models (AASIST, Wav2Vec~2.0, and Whisper) in an equal-weight ensemble, and compresses them through structured pruning and quantization, shrinking the ensemble to a small fraction of its original footprint. Evaluated on four public datasets under a strict cross-dataset protocol in which all models are fine-tuned solely on ASVspoof 2019, the compressed ensemble attains the lowest average Equal Error Rate across the unseen corpora among all evaluated systems, surpassing GB-scale foundation models. These results show that generalization and edge deployability are not in tension.
\end{abstract}


\IEEEpeerreviewmaketitle

\input{chap01.tex}
\input{chap02.tex}
\input{chap03.tex}
\input{chap04.tex}
\input{chap05.tex}
\input{chap06.tex}
\input{chap07.tex}
\label{endofbody}

\bibliographystyle{IEEEtran}
\bibliography{citation}

\end{document}

%% file: chap01.tex
\section{Introduction}
\label{ch:introduction}

Advances in speech synthesis and voice conversion have made it easy to generate audio that convincingly imitates a target speaker. Although these techniques enable legitimate applications, they have also produced tangible harms: attackers have used cloned voices to authorize fraudulent transfers, and fabricated recordings of public figures to spread misinformation~\cite{yi2023audio}. Reliable \emph{audio deepfake detection}, which distinguishes bona fide speech from synthesized or converted speech, has therefore become a security requirement rather than an academic exercise.

\subsection{Motivation and Problem Statement}
\label{sec:intro_problem}

Detection systems have largely saturated standard benchmarks such as ASVspoof~2019~\cite{todisco2019asvspoof}, yet two obstacles separate those numbers from real-world deployment. The first is \emph{cross-dataset generalization}. A deployed detector will almost never encounter audio drawn from exactly the same distribution as its training set: spoofing algorithms, recording devices, codecs, and background conditions all change once a system leaves the laboratory. Under such dataset shift, a detector that excels on the distribution it was trained on may fail unpredictably on another corpus~\cite{yamagishi2021asvspoof}. The cross-dataset setting, in which a model is trained on one corpus and tested on others, is therefore a far more faithful proxy for practical reliability than the conventional within-dataset evaluation.

The second obstacle is computational cost. To protect users from real-time communication fraud, detectors must run on resource-constrained edge platforms, yet the prevailing trend toward massive self-supervised foundation models (e.g., WavLM-Large~\cite{chen2022wavlm}) has produced model sizes reaching 3.6~GB, placing them out of reach of such hardware. On-device detection is moreover desirable for reasons beyond efficiency alone: processing audio locally avoids transmitting potentially sensitive voice data to a remote server, and it eliminates the network round-trip latency that would otherwise hinder real-time use, such as flagging a synthetic voice during a live telephone call.

Crucially, these two obstacles are not independent but fundamentally intertwined. Recent studies have shown~\cite{muller2022does,li2024cross} that the large-scale foundation models most capable of bridging the cross-dataset generalization gap (e.g., XLS-R-based detectors~\cite{zhang2024sls} and WavLM-Large~\cite{chen2022wavlm}) are precisely the ones whose computational footprint makes edge deployment impractical. Conversely, lightweight task-specific models that meet deployment constraints often lack the representational capacity for robust cross-domain performance. This creates a dilemma where solving one obstacle tends to exacerbate the other, motivating the need for a unified approach that simultaneously addresses both generalization and efficiency.

\subsection{Approach and Scope}
\label{sec:intro_approach}

This paper addresses the two obstacles jointly through a compact ensemble detector that combines three architecturally complementary models, AASIST, Wav2Vec~2.0, and Whisper, by equal-weight late fusion. Because the three are trained on different objectives, they respond to different kinds of synthetic artifacts, so the robustness of the ensemble comes from this diversity rather than from the capacity of any single branch. That distinction licenses the second half of the design: capacity that is not the source of robustness can be removed without forfeiting it.

That second half is an asymmetric compression pipeline: rather than applying one uniform recipe to the whole ensemble, it allocates pruning depth and numerical precision to each branch according to its size and redundancy, so that the two large Transformer branches absorb most of the reduction while the small, precision-critical AASIST branch is preserved. Structured pruning and low-bit quantization together take the ensemble from 826.0~MB to 54~MB, a 93\% reduction, leaving the deployed detector nearly seventy times smaller than GB-scale foundation-model detectors such as WavLM-Large and well within the storage budget of a commodity smartphone. Both stages run offline, so the reduction is paid for once, before deployment, and costs nothing at inference time. Crucially, this compression is not merely a cost paid for deployability: the compressed ensemble generalizes \emph{better} than its uncompressed FP32 counterpart on all three out-of-domain corpora, consistent with capacity reduction acting as implicit regularization. The pipeline is detailed in Section~\ref{sec:method_compression}.

All branches are fine-tuned for detection solely on ASVspoof~2019~\cite{todisco2019asvspoof}, which serves as the in-domain source because it remains the most widely recognized benchmark in the field. The compressed ensemble is then evaluated, without any adaptation, on three out-of-domain corpora, each probing a different axis of distribution shift: the DSD Corpus~\cite{dsdcorpus2024} for high synthesizer diversity, the Fake-or-Real (FoR) dataset~\cite{reimao2019dataset} for acoustic environment mismatch, and the In-the-Wild dataset~\cite{muller2022does} for real-world media degradation. This train-on-standard, test-on-diverse design reflects the realistic case in which target-domain data is unavailable at training time.

The investigation is deliberately scoped in two ways. First, it targets the logical-access setting (synthetic and voice-converted speech) rather than physical replay attacks. Second, efficiency is characterized primarily by the model's storage footprint, which is the binding constraint for on-device memory, while a full latency and energy study on physical hardware is left to future work. Note further that two of the three branches (Wav2Vec~2.0 and Whisper) are themselves pretrained foundation models; the contribution of this paper therefore lies in compressing and combining such models into a compact ensemble that preserves their robustness, rather than in claiming that architectural design alone can substitute for large-scale pretraining. Together, these choices keep the study focused on its central question: whether a compact ensemble can match or surpass foundation-model robustness under genuine distribution shift.

\subsection{Contributions}
\label{sec:intro_contrib}

The main contributions of this paper are summarized as follows:
\begin{itemize}
    \item \textbf{A Lightweight, Edge-Deployable Detector:}
    This paper shows that the resulting system can be compressed to a small fraction of its original footprint, making it lightweight enough for on-device deployment on commodity mobile and edge hardware, rather than the server-scale resources that foundation-model detectors require.

    \item \textbf{A Multi-Branch Ensemble Architecture:}
    This paper combines three architecturally dissimilar detectors (AASIST, Wav2Vec~2.0, and Whisper) through late fusion. Because the branches respond to different kinds of synthetic artifacts, their combination attains cross-domain robustness that no single branch achieves alone, without resorting to a monolithic large-scale architecture.

    \item \textbf{Superior Cross-Dataset Robustness:}
    On three unseen domains, namely the DSD Corpus, Fake-or-Real, and In-the-Wild, the compressed system attains the lowest average Equal Error Rate among all evaluated systems, surpassing GB-scale foundation models, while never accessing target-domain data or performing any adaptation.
\end{itemize}

\subsection{Organization of the Paper}
\label{sec:intro_outline}

The remainder of this paper is organized as follows. Section~\ref{ch:relatedwork} reviews related work and Section~\ref{ch:preliminaries} introduces the necessary preliminaries. Section~\ref{ch:methodology} describes the proposed ensemble architecture and its compression pipeline, and Section~\ref{ch:experiments} details the experimental setup. Section~\ref{ch:resultsandanalysis} presents the results and efficiency analysis and discusses their implications and the directions for future work they suggest, and Section~\ref{ch:conclusionandfutureworks} concludes the study.

%% file: chap02.tex
\section{Related Work}
\label{ch:relatedwork}

\subsection{Audio Deepfake Detection Methods}
\label{sec:rw_methods}

Research on audio deepfake detection has produced a wide range of methods, from hand-crafted spectral features paired with shallow classifiers, to end-to-end networks operating directly on raw waveforms, to detectors built on large pretrained speech models~\cite{yi2023audio}. For the purposes of this paper, these methods are grouped along the axis that matters most for deployment, namely model scale: compact, task-specific architectures on one side and large-scale foundation models on the other.

\subsubsection{Task-Specific Models}
\label{subsec:rw_aasist}

A prominent line of work designs compact architectures tailored to the spoofing-detection problem. AASIST is a representative example, relating artifacts across sub-bands and time intervals through heterogeneous graph attention networks \cite{jung2022aasist}. Other widely used compact detectors include RawNet2, which operates end-to-end on the raw waveform \cite{tak2021end}, and LFCC-LCNN, which pairs cepstral features with a light convolutional network \cite{lavrentyeva2019am}. Such models are remarkably parameter-efficient, with AASIST occupying roughly 3.7~MB, and achieve excellent in-domain accuracy. Their parameters, however, are highly tuned to the artifacts of the training distribution, so their performance degrades substantially under unseen synthesizers or recording conditions, exposing a fundamental tension between compactness and generalization.

\subsubsection{Large-Scale Foundation Models}
\label{subsec:rw_ssl}

Detectors built on large pretrained speech models, such as the self-supervised Wav2Vec~2.0 \cite{baevski2020wav2vec2} and the weakly supervised Whisper \cite{radford2023robust}, occupy the opposite end of the spectrum. Pretraining on massive and diverse corpora yields transferable representations that are markedly more robust across domains, and fine-tuning such front ends together with data augmentation achieves state-of-the-art generalization to unseen attacks \cite{tak2022automatic}.

This robustness comes at a steep cost. The XLS-R-SLS detector, built on a Wav2Vec~2.0-XLS-R backbone, exceeds 1.3~GB \cite{zhang2024sls}, and WavLM-Large is larger still at roughly 3.6~GB \cite{chen2022wavlm}, which makes them impractical to deploy on memory-constrained edge devices. The result is a pronounced ``deployment gap'' between the models that generalize best and the resource budgets of the applications that need them.

\subsection{Model Compression for Edge Deployment}
\label{sec:rw_compression}

One response to this gap is model compression, which offers a mature toolbox for reducing a network's memory footprint while preserving accuracy. Pruning removes redundant parameters; because unstructured sparsity is difficult to accelerate on commodity hardware, structured pruning, which removes whole channels, attention heads, or layers, is preferred when the deployment target is a standard device \cite{li2017pruning}. Large networks are consistently found to be over-parameterized enough to tolerate such removal, and pruning combines well with quantization \cite{han2016deep}, which lowers the numerical precision of weights from 32-bit floating point to 8-bit or 4-bit integers \cite{jacob2018quantization}. Comprehensive surveys catalog the resulting design space \cite{gholami2022survey}, and knowledge distillation, in which a compact student is trained to mimic a larger teacher \cite{hinton2015distilling}, provides a complementary route that this paper does not pursue.

Most such work, however, compresses a \emph{single} model and validates it in domain. The problem addressed here differs in two respects: the object of compression is a \emph{heterogeneous ensemble} of three architecturally dissimilar models, and the property that must be preserved is \emph{cross-dataset} robustness rather than in-domain downstream accuracy. As the experiments will show, meeting both requirements calls for allocating compression effort unevenly across the branches, compressing the large, redundant Transformers aggressively while leaving the compact AASIST almost untouched, rather than applying a single uniform scheme to the whole system.

\subsection{Ensemble Learning for Spoofing Detection}
\label{sec:rw_ensemble}

Ensemble learning combines the predictions of multiple models to improve robustness and stability, and it has a long history in anti-spoofing. A common strategy is to learn data-driven fusion weights that optimally combine heterogeneous base detectors; Chettri et al., for example, employed logistic regression to optimize fusion weights across a diverse set of anti-spoofing subsystems \cite{chettri2019ensemble}. Such learned weighting can be effective in domain, but it risks overfitting to the validation distribution, which is damaging precisely in the cross-dataset settings where robustness matters most. The benefit of an ensemble, moreover, hinges less on the precision of its weights than on the \emph{diversity} of its members: combining models that already agree provides little gain, whereas combining models that fail on different inputs yields the largest improvement. Both observations motivate the design adopted here, namely a parameter-free equal-weight fusion of three deliberately heterogeneous architectures rather than several variants of a single model.

\subsection{Cross-Dataset Generalization}
\label{sec:rw_generalization}

The ASVspoof challenge series has been the primary driver of progress in this field, providing common protocols, standardized datasets, and the Equal Error Rate (EER) as the de facto primary metric for anti-spoofing \cite{todisco2019asvspoof,yamagishi2021asvspoof}. As competitive systems converge on these evaluation sets, however, the benchmark can no longer discriminate between them, and the field's attention has shifted from in-domain accuracy toward generalization. M\"uller et al.\ were among the first to systematically demonstrate the fragility of benchmark-optimized detectors, showing that systems achieving near-perfect scores on standard benchmarks degrade substantially on realistic, unseen ``in-the-wild'' data \cite{muller2022does}. More recently, Li et al.\ constructed a cross-domain audio deepfake dataset spanning diverse zero-shot text-to-speech systems, confirming that domain shift remains a critical and largely unsolved problem even for large self-supervised models \cite{li2024cross}. Other work approaches the problem from the training side; Yang et al., for instance, proposed a risk-aware style alignment framework that explicitly targets distribution shift \cite{yang2025generalizable}. Collectively, these findings establish cross-dataset generalization as a central open challenge and motivate the multi-dataset evaluation protocol adopted in this paper.

It is worth distinguishing this notion from the related but distinct problem of adversarial robustness: cross-dataset generalization concerns naturally occurring distribution shift, such as new synthesizers, recording devices, and transmission channels, whereas adversarial robustness concerns deliberately crafted perturbations. This paper focuses on the former, which is the more immediate obstacle to real-world deployment, while recognizing adversarial robustness as an important complementary direction.

%% file: chap03.tex
\section{Preliminaries}
\label{ch:preliminaries}

\subsection{Problem Formulation}
\label{sec:pre_problem}

Audio deepfake detection is formulated as a binary classification problem. Let $x$ denote an input speech utterance drawn from an input space $\mathcal{X}$, and let $y \in \{0, 1\}$ denote its label, where $y = 0$ corresponds to bona fide (genuine) speech and $y = 1$ corresponds to spoofed (synthetic or manipulated) speech. A detector is a function
\begin{equation}
f_\theta : \mathcal{X} \rightarrow [0, 1],
\end{equation}
parameterized by $\theta$, that maps an utterance to the estimated posterior probability $p = f_\theta(x)$ that the utterance is spoofed. The utterance is declared spoofed if $p > \tau$ for a decision threshold $\tau$, and bona fide otherwise.

The setting studied here is \emph{cross-dataset generalization}. Rather than assuming that training and deployment data are drawn from a common distribution, the detector is fitted on samples from $\mathcal{D}_{\text{train}}$ and evaluated on one or more distinct distributions $\mathcal{D}_{\text{test}} \neq \mathcal{D}_{\text{train}}$, with no access to samples from $\mathcal{D}_{\text{test}}$ at training time. Performance is therefore reported separately for the in-domain case $\mathcal{D}_{\text{test}} = \mathcal{D}_{\text{train}}$ and for the out-of-domain case.

\subsection{Foundations of the Base Architectures}
\label{sec:pre_backbones}

\subsubsection{Graph Attention Networks}
\label{subsec:pre_gat}

Graph attention networks generalize the attention mechanism to graph-structured data: rather than using fixed weights, each node aggregates information from its neighbors through learnable, content-dependent attention coefficients, allowing the model to emphasize the most informative connections. In the anti-spoofing context, AASIST represents an utterance as a heterogeneous graph whose nodes correspond to salient regions in the spectral and temporal domains \cite{jung2022aasist}. This structural prior makes the model both highly parameter-efficient and well suited to capturing the localized spectral inconsistencies that many synthesis and voice-conversion methods introduce.

\subsubsection{Self-Supervised and Weakly Supervised Speech Representations}
\label{subsec:pre_ssl}

Self-supervised learning (SSL) trains a model on large quantities of unlabeled audio by solving a pretext task, yielding general-purpose representations that can subsequently be fine-tuned for downstream problems. Wav2Vec~2.0 learns such representations with a contrastive objective that requires the model to identify the correct quantized latent for masked spans of the input waveform \cite{baevski2020wav2vec2}. Whisper follows a complementary, weakly supervised route, training an encoder--decoder on a very large and diverse corpus of paired audio and transcripts \cite{radford2023robust}; its encoder produces semantically rich, channel-robust features. Because these models are exposed to far more speech, and far more varied speech, than any single anti-spoofing corpus contains, the representations they provide transfer well to unseen domains, which is the property exploited by the two Transformer branches of the proposed ensemble.

\subsection{Structured Pruning}
\label{sec:pre_pruning}

Model pruning reduces the number of parameters in a neural network by removing those that contribute least to its predictions. Pruning methods are broadly divided into two categories. \emph{Unstructured} pruning removes individual weights, producing sparse weight matrices \cite{han2015learning}; although this can achieve high compression rates, the resulting irregular sparsity is difficult to exploit on commodity hardware, so the practical speed-up is often limited. \emph{Structured} pruning instead removes entire structural units, such as channels, convolutional filters, attention heads, or complete Transformer layers, yielding a smaller dense network that runs efficiently on standard hardware without specialized sparse kernels \cite{li2017pruning}. Removing whole Transformer layers in particular has been shown to be an effective way to reduce model depth while retaining most of the network's accuracy \cite{fan2020layerdrop}.

A central question in structured pruning is how to rank the importance of candidate units. A widely used and computationally inexpensive criterion is the magnitude of a unit's parameters, measured by the $L_2$-norm: units with smaller norms are assumed to contribute less to the network's output and are pruned first. For a structural unit (e.g., a layer) with parameter vector $\mathbf{w}$, its importance is computed as
\begin{equation}
\label{eq:importance}
I(\mathbf{w}) = \frac{\lVert \mathbf{w} \rVert_2}{\sqrt{n}},
\end{equation}
where $n$ is the number of parameters in the unit and the normalization by $\sqrt{n}$ allows a fair comparison between units of different sizes. The units are then ranked by $I(\mathbf{w})$, and only the most important ones are retained. This paper applies this principle at the granularity of entire Transformer encoder layers, as detailed in Section~\ref{ch:methodology}.

\subsection{Neural Network Quantization}
\label{sec:pre_quantization}

Quantization reduces the numerical precision used to represent a model's weights (and optionally its activations), typically mapping 32-bit floating-point (FP32) values to low-bit integers such as 8-bit (INT8) or 4-bit (INT4). This shrinks the model's storage footprint by a factor of roughly four for INT8 and eight for INT4, and can also accelerate inference, since integer arithmetic is faster and more energy-efficient than floating-point arithmetic on most CPUs.

The standard affine quantization scheme maps a floating-point value $w$ to an integer $w_q$ via a scaling factor $S$ and an integer zero-point $Z$ \cite{jacob2018quantization}:
\begin{equation}
w_q = \mathrm{clamp}\!\left(\mathrm{round}\!\left(\frac{w}{S}\right) + Z,\; q_{\min},\; q_{\max}\right),
\end{equation}
where $[q_{\min}, q_{\max}]$ is the representable integer range for the chosen bit-width (e.g., $[-128, 127]$ for INT8 and $[-8, 7]$ for INT4). Two variants are commonly distinguished. In \emph{symmetric} quantization, the zero-point is fixed at $Z = 0$ and the scale is derived from the maximum absolute value of the tensor; this is simple and efficient but assumes a roughly symmetric value distribution. In \emph{asymmetric} quantization, $Z$ is non-zero and the scale spans the full $[\min, \max]$ range of the tensor, which represents skewed distributions more faithfully at the cost of a slightly more complex mapping.

The bit-width need not be the same for every component of a model. Since lower bit-widths yield greater compression but introduce larger quantization error, assigning the bit-width of each component according to its size and its sensitivity to quantization error, preserving higher precision where it is critical to accuracy while compressing aggressively where redundancy is high, achieves a more favorable accuracy--size trade-off than applying a single bit-width uniformly.

One practical subtlety governs whether sub-8-bit quantization delivers its nominal saving: most deep-learning frameworks store low-bit integers inside 8-bit containers, so INT4 weights occupy the same space as INT8 unless they are explicitly \emph{bit-packed} at serialization time and unpacked when the model is loaded. Because this unpacking happens once at load time rather than during each forward pass, it adds no per-inference overhead, and the primary benefit of INT4 in this paper is the reduced storage footprint rather than faster computation.

\subsection{Ensemble Learning and Late Fusion}
\label{sec:pre_ensemble}

Ensemble learning improves predictive reliability by combining several models rather than relying on a single one \cite{dietterich2000ensemble}. Ensembles can be combined at different stages of the pipeline: \emph{early} (feature-level) fusion concatenates intermediate representations before a shared classifier, whereas \emph{late} (decision-level) fusion combines the final per-model predictions.

This paper adopts late fusion by averaging the per-branch spoof probabilities. Late fusion keeps the branches fully decoupled, so that each can be trained, pruned, and quantized independently, and adds negligible computation at inference time. Formally, $M$ base detectors $\{f_{\theta_1}, \dots, f_{\theta_M}\}$ each produce a probability $p_m = f_{\theta_m}(x)$ for an input utterance, and equal-weight late fusion computes the ensemble score as
\begin{equation}
\label{eq:fusion}
\bar{p} = \frac{1}{M} \sum_{m=1}^{M} p_m,
\end{equation}
which is then thresholded to yield the final decision. The effectiveness of such averaging rests on the statistical fact that, when the per-model errors are unbiased and only weakly correlated, averaging reduces the variance of the combined estimate without increasing its bias; the more diverse the members, the greater this variance reduction. This is why an ensemble of architecturally heterogeneous models, which are unlikely to make the same mistakes, is expected to outperform both its individual members and an ensemble of near-identical models.

%% file: chap04.tex
\section{Methodology}
\label{ch:methodology}

To address the challenge of cross-dataset generalization while maintaining a compact model footprint for edge deployment, this paper proposes a multi-branch parallel architecture optimized through an asymmetric model compression pipeline.

\subsection{System Architecture and Inference Pipeline}
\label{sec:method_architecture}

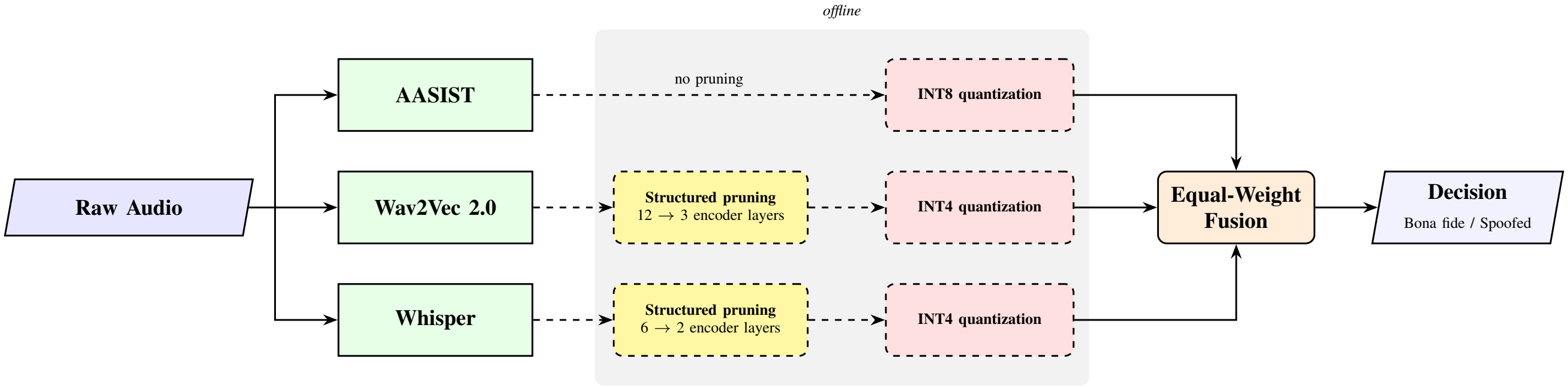
\begin{figure*}[t]
\centering
\resizebox{\textwidth}{!}{%
\begin{tikzpicture}[
    base/.style={draw, thick, text centered, minimum height=1.15cm, align=center},
    input/.style={base, trapezium, trapezium left angle=80, trapezium right angle=100, fill=blue!10, minimum width=2.5cm},
    model/.style={base, rectangle, fill=green!10, minimum width=3.1cm},
    prune/.style={base, rectangle, rounded corners, dashed, fill=yellow!45, minimum width=3.1cm, font=\scriptsize},
    quant/.style={base, rectangle, rounded corners, dashed, fill=red!12, minimum width=3.0cm, font=\scriptsize},
    process/.style={base, rectangle, rounded corners, fill=orange!15, minimum width=2.5cm},
    arrow/.style={-Stealth, thick},
    offarrow/.style={-Stealth, thick, dashed}
]

\fill [black!5, rounded corners] (6.75,-1.25) rectangle (14.65,-6.95);
\node [font=\scriptsize\itshape, anchor=south] at (10.7,-1.2) {offline};

\node (input) [input, minimum height=0.9cm] at (-0.7,-4.1) {\textbf{Raw Audio}};

\node (aasist)  [model] at (4.2,-2.3) {\textbf{AASIST}};
\node (wav2vec) [model] at (4.2,-4.1) {\textbf{Wav2Vec~2.0}};
\node (whisper) [model] at (4.2,-5.9) {\textbf{Whisper}};

\node (wp) [prune] at (8.6,-4.1) {\textbf{Structured pruning}\\12 $\rightarrow$ 3 encoder layers};
\node (sp) [prune] at (8.6,-5.9) {\textbf{Structured pruning}\\6 $\rightarrow$ 2 encoder layers};

\node (aq) [quant] at (12.9,-2.3) {\textbf{INT8 quantization}};
\node (wq) [quant] at (12.9,-4.1) {\textbf{INT4 quantization}};
\node (sq) [quant] at (12.9,-5.9) {\textbf{INT4 quantization}};

\node (fusion) [process] at (17.0,-4.1) {\textbf{Equal-Weight}\\\textbf{Fusion}};
\node (output) [input, fill=blue!5] at (20.7,-4.1) {\textbf{Decision}\\[1pt]{\scriptsize Bona fide / Spoofed}};

\coordinate (split) at ([xshift=-1.0cm]wav2vec.west);
\draw [thick] (input.east) -- (split);
\draw [arrow] (split) |- (aasist.west);
\draw [arrow] (split) -- (wav2vec.west);
\draw [arrow] (split) |- (whisper.west);

\draw [offarrow] (aasist.east) -- (aq.west)
      node[midway, above, font=\scriptsize] {no pruning};
\draw [offarrow] (wav2vec.east) -- (wp.west);
\draw [offarrow] (whisper.east) -- (sp.west);
\draw [offarrow] (wp.east) -- (wq.west);
\draw [offarrow] (sp.east) -- (sq.west);

\draw [arrow] (aq.east) -| (fusion.north);
\draw [arrow] (wq.east) -- (fusion.west);
\draw [arrow] (sq.east) -| (fusion.south);
\draw [arrow] (fusion.east) -- (output.west);

\end{tikzpicture}%
}
\caption[Architecture of the Proposed Ensemble.]{Architecture of the proposed ensemble. Solid boxes and arrows are executed at inference time: the three branches process the same input in parallel and their spoof probabilities are averaged. Dashed boxes on the shaded band are the structured pruning and quantization stages, applied once to the weights before deployment and adding no inference-time cost.}
\label{fig:system_architecture}
\end{figure*}

The proposed system follows a multi-branch parallel configuration, allowing it to capture orthogonal acoustic artifacts simultaneously. As illustrated in Figure~\ref{fig:system_architecture}, each base model is first individually compressed after training via structured pruning and quantization (detailed in Section~\ref{sec:method_compression}) to reduce the overall model size. At inference time, a standardized 16 kHz audio input is routed into the three compressed base models in parallel. The AASIST branch produces a spoof probability directly from its graph-attention backbone, while the Wav2Vec~2.0 and Whisper branches extract frame-level representations with their pruned and quantized encoders and pass them to lightweight LCNN heads that emit per-branch probabilities. These three probabilities are then averaged by a simple equal-weight fusion mechanism. This late-fusion paradigm prevents the decision from being dominated by a single architecture's inductive bias, thereby enhancing the overall robustness against diverse spoofing algorithms in unseen domains.

Crucially, the compressed ensemble is deployed exactly as stored: no branch is expanded back to full FP32 precision, so the 54~MB footprint of the compressed ensemble is also the footprint of the deployed model. The system moreover has no shared trunk or jointly trained fusion module, so each branch can be developed, compressed, and even replaced independently without retraining the others.

\subsection{Selection of Base Models}
\label{sec:meth_models}

The ensemble incorporates three architectures with complementary feature extraction capabilities to address the diversity of modern synthetic speech.

The selection of these three specific models is guided by two principles: \emph{architectural diversity} and \emph{compression potential}. Rather than combining multiple variants of a single architecture, which would likely make correlated errors and fail to generalize robustly under distribution shift, this paper deliberately combines models from three distinct paradigms: a task-specific graph neural network (AASIST), a self-supervised foundation model (Wav2Vec~2.0), and a multi-task weakly supervised model (Whisper). The three models also span a wide range of sizes, from the compact AASIST to the far larger Transformer backbones, offering different precision--efficiency trade-offs that can be selectively compressed according to each branch's sensitivity and redundancy, as detailed in Section~\ref{sec:method_compression}.

The choice of \emph{three} models reflects a deliberate balance between ensemble diversity and storage cost. The count cannot be reduced without cost, as the ablation in Section~\ref{sec:res_ablation_models} shows that discarding any single branch degrades both average accuracy and average EER. Nor is a larger ensemble warranted: a fourth pretrained branch would enlarge the compressed footprint (Section~\ref{sec:meth_footprint}) by roughly 20--34~MB for an encoder of the same scale as those already used, and by substantially more for any of the GB-scale backbones.

\subsubsection{Task-Specific Backbone: AASIST}
\label{subsec:meth_aasist}

AASIST \cite{jung2022aasist} contributes sensitivity to fine-grained, localized artifacts, such as the unnatural spectral and temporal discontinuities characteristic of many synthesis and voice-conversion pipelines. Being inherently compact, it serves as an efficient, task-specific anchor for the ensemble.

\subsubsection{Self-Supervised Backbone: Wav2Vec~2.0}
\label{subsec:meth_wav2vec}

Wav2Vec~2.0 \cite{baevski2020wav2vec2} contributes general-purpose acoustic representations that capture long-range dependencies a task-specific detector may overlook. Because these representations are learned from large, diverse speech corpora rather than from a fixed set of spoofing attacks, this branch is comparatively insensitive to the specific synthesizers seen during fine-tuning, which makes it valuable for generalizing to unseen attacks.

\subsubsection{Semantic-Rich Backbone: Whisper}
\label{subsec:meth_whisper}

The encoder of Whisper-Base \cite{radford2023robust} contributes phonetic and semantic cues, aiding the discrimination of synthetic prosodic unnaturalness. Having been trained on a very large corpus of weakly supervised, multilingual audio, it is also particularly robust to channel and recording variability, which complements the other two branches when the input deviates from clean studio conditions.

The rationale for combining these three backbones lies in their \emph{orthogonal inductive biases}: a task-specific structural prior tuned to spectro-temporal spoofing cues, general-purpose self-supervised acoustic representations, and semantically rich, channel-robust features from large-scale weak supervision. Because the three models tend to fail on different inputs, their errors are only weakly correlated, so fusing them is expected to be at least as reliable as the best individual branch, an expectation borne out by the cross-dataset results in Section~\ref{ch:resultsandanalysis}. Alternative configurations are less attractive: three Transformer-based models would multiply the storage cost without introducing a new inductive bias, whereas three lightweight task-specific detectors would share the same artifact-level assumptions and forfeit the cross-domain robustness that large-scale pretraining contributes.

\subsection{Model Compression Strategy for Edge Deployment}
\label{sec:method_compression}

To reduce the ensemble to a footprint suited to mobile storage while maintaining the robustness of large-scale models, an asymmetric compression pipeline is applied offline. The pipeline is termed \emph{asymmetric} because it treats the three branches differently according to their size and redundancy, rather than applying a single uniform recipe to all of them. The two large Transformer branches, which dominate the memory budget and contain substantial architectural redundancy, undergo both structured pruning and aggressive INT4 quantization; the already-tiny AASIST, by contrast, bypasses pruning entirely and is quantized only to INT8 in order to protect its numerical precision. Both stages are performed offline, after training and before deployment, so they add no overhead at inference time. The two stages are detailed in turn below.

\subsubsection{Structured Pruning}
\label{subsec:meth_pruning}

Structured pruning is performed on the Transformer-based models (Wav2Vec~2.0 and Whisper) at the granularity of entire encoder layers \cite{li2017pruning, fan2020layerdrop}, while AASIST is left unpruned. Each encoder layer is scored by its normalized $L_2$-norm $I(\mathbf{w})$, defined in Eq.~\eqref{eq:importance}; the layers are then ranked, and only the most important ones are retained while the remaining whole layers are discarded.

After the lowest-ranked layers are removed, the pruned model is briefly fine-tuned so that the surviving layers can absorb the function previously performed by their discarded neighbors, which is what allows such an aggressive reduction in depth to be achieved with only a marginal loss in accuracy.

\subsubsection{Quantization}
\label{subsec:meth_quantization}

Following the pruning stage, all three branches are quantized, with the bit-width of each assigned according to its size and sensitivity \cite{jacob2018quantization}. The AASIST branch is quantized to \textbf{INT8} using symmetric quantization:
\begin{equation}
\label{eq:int8}
\begin{aligned}
W_{INT8} &= \text{clamp}\left(\text{round}\left(\frac{W_{FP32}}{S}\right), -128, 127\right), \\[2pt]
S &= \frac{\max\left(|W_{FP32}|\right)}{127}.
\end{aligned}
\end{equation}
The two Transformer branches are quantized more aggressively to \textbf{INT4} using asymmetric quantization:
\begin{equation}
\label{eq:int4}
\begin{aligned}
W_{INT4} &= \text{clamp}\left(\text{round}\left(\frac{W_{FP32}}{S}\right) + Z, -8, 7\right), \\[2pt]
S &= \frac{\max(W_{FP32}) - \min(W_{FP32})}{15},
\end{aligned}
\end{equation}
where $S$ is the scaling factor and $Z$ is the zero-point. The zero-point is computed as
\begin{equation}
\label{eq:zeropoint}
Z = \mathrm{clamp}\!\left(\mathrm{round}\!\left(q_{\min} - \frac{\min(W_{FP32})}{S}\right),\; q_{\min},\; q_{\max}\right),
\end{equation}
with $q_{\min} = -8$ and $q_{\max} = 7$, so that the smallest weight in the tensor maps to the lowest representable integer. To realize a genuine 4-bit footprint, every two INT4 values (offset to the range $[0, 15]$) are bit-packed into a single byte. This quantization stage compresses the pruned ensemble from 430.72 MB to 54.01 MB; combined with the preceding pruning step, the full pipeline reduces the total ensemble footprint from 826.0 MB to approximately 54 MB, a 93\% reduction, making the ensemble practical to deploy on resource-constrained, CPU-based edge devices.

\subsection{Ensemble Strategy: Simple Equal-Weight Fusion}
\label{sec:meth_ensemble}

The three branch probabilities are combined by the parameter-free equal-weight average of Eq.~\eqref{eq:fusion}, with $M = 3$, and each utterance is then assigned to its more probable class. This soft-voting rule leverages the full probability distributions rather than just the final binary predictions of hard voting, providing richer information that is particularly beneficial in cross-dataset scenarios, where the confidence scores help balance the contributions of different models and mitigate the impact of overconfident predictions from any single branch.

The cross-dataset protocol sharpens the case for uniform weights. Any non-uniform weighting must be estimated on a domain that is observable at training time, yet the relative reliability of the three branches shifts with the synthesizer family, the recording channel, and the codec of the incoming audio; weights tuned on the source corpus therefore risk encoding its idiosyncrasies rather than a transferable ordering among the branches. An exploratory grid search over branch weightings carried out during development bears this out: the best-performing weighting varied considerably from one corpus to another, so no single tuned configuration could be justified for a deployment domain that is unknown in advance. The final system accordingly fixes uniform weights, trading whatever gain a corpus-specific weighting might offer for behavior that is invariant across domains, at a fusion cost of a single summation and scaling.

\subsection{Computational and Storage Footprint}
\label{sec:meth_footprint}

A key practical property of the proposed architecture is that its three branches operate independently until the final fusion step, which has two consequences for efficiency. First, because fusion is a parameter-free average of three scalar probabilities, the ensemble's serialized storage footprint is simply the sum of its compressed branch checkpoints: 0.29~MB (AASIST, INT8), 19.97~MB (Wav2Vec~2.0, INT4), and 33.75~MB (Whisper, INT4), for a total of roughly 54~MB with no additional fusion parameters.\footnote{These per-branch figures are the sizes of the serialized quantized weights deployed for inference, and are therefore not directly comparable to the larger FP32 checkpoint sizes reported for the baselines in Section~\ref{ch:resultsandanalysis}, which additionally store training-time state such as optimizer buffers. Measured on its weights alone, AASIST's reduction from FP32 to INT8 corresponds to the expected factor of roughly four.} Second, because the branches are mutually independent, they can in principle be executed sequentially to bound peak memory usage, loading and evaluating one branch at a time, which is advantageous on devices with limited RAM.

%% file: chap05.tex
\section{Experimental Setup}
\label{ch:experiments}

\subsection{Datasets}
\label{sec:exp_datasets}

Four public datasets are utilized in this paper. While ASVspoof 2019 serves as the in-domain training source, the DSD Corpus, Fake-or-Real (FoR), and In-the-Wild datasets provide diverse target domains for evaluating cross-dataset generalization. Table~\ref{tab:dataset_summary} summarizes their key statistics.

\begin{table}[htbp]
\centering
\caption{Datasets used in this paper. Counts refer to the partitions evaluated here; all audio is 16-bit PCM resampled to 16~kHz.}
\label{tab:dataset_summary}
\begin{tabular}{lccc}
\toprule
\textbf{Dataset} & \textbf{Total} & \textbf{Bona Fide} & \textbf{Spoofed} \\
\midrule
ASVspoof 2019 (LA) \cite{todisco2019asvspoof} & 121{,}461 & 12{,}483 & 108{,}978 \\
DSD Corpus \cite{dsdcorpus2024}             & 10{,}000 & 5{,}000 & 5{,}000 \\
Fake-or-Real (FoR) \cite{reimao2019dataset} & 4{,}338 & 1{,}968 & 2{,}370 \\
In-the-Wild \cite{muller2022does}           & 31{,}779 & 19{,}963 & 11{,}816 \\
\bottomrule
\end{tabular}
\end{table}

The four datasets are deliberately chosen to probe complementary axes of generalization, ranging from a controlled in-domain benchmark to uncontrolled real-world recordings:
\begin{itemize}
    \item \textbf{ASVspoof 2019 (LA)} \cite{todisco2019asvspoof} is the standard logical-access benchmark of the ASVspoof challenge series, in which spoofed utterances are generated by a diverse set of text-to-speech and voice-conversion algorithms under clean conditions. It provides official training, development, and evaluation partitions and serves as the in-domain training source throughout this paper.
    \item \textbf{DSD Corpus} \cite{dsdcorpus2024} pairs bona fide speech drawn from established corpora with synthetic speech produced by a wide range of open-source synthesizers and commercial services, making it well suited for assessing robustness to \emph{unseen synthesizers}. A class-balanced subset of 10{,}000 utterances is curated for cross-dataset evaluation.
    \item \textbf{Fake-or-Real (FoR)} \cite{reimao2019dataset} is a large-scale corpus that contrasts genuine recordings with synthetic speech from numerous modern text-to-speech systems. Its varied acoustic conditions make it a strong test of robustness to recording-environment mismatch. This paper evaluates on the official \texttt{for-original} testing split (1{,}968 bona fide and 2{,}370 spoofed utterances).
    \item \textbf{In-the-Wild} \cite{muller2022does} comprises bona fide and deepfake clips of public figures collected from publicly available online media. Because the audio is subject to uncontrolled recording, compression, and transmission artifacts, it represents the most challenging real-world distribution shift considered in this paper.
\end{itemize}

\subsection{Evaluation Protocol}
\label{sec:exp_protocol}

All detector-head training and downstream fine-tuning are performed exclusively on the \textbf{ASVspoof 2019} training set, following its official training, development, and evaluation splits; the pretrained speech backbones are used as initialization and are adapted to the detection task during this fine-tuning. The resulting models are then evaluated across all four datasets: ASVspoof 2019 itself constitutes the within-dataset (in-domain) test, while the DSD Corpus, FoR, and In-the-Wild datasets serve as entirely unseen cross-dataset (out-of-domain) tests. Withholding all three target corpora from training is intentionally stringent: it ensures that the cross-dataset results reflect genuine generalization rather than any form of adaptation to the target domain, and it mirrors the deployment scenario in which a detector is trained once on the data available at development time and must thereafter operate on audio that could not be anticipated when the model was built.

\subsection{Implementation Details}
\label{sec:exp_implementation}

\subsubsection{Preprocessing Pipeline and Feature Extraction}
\label{subsec:exp_preproc}

All audio samples are standardized through a unified preprocessing pipeline, since differences in input formatting can confound the evaluation of the models themselves. Every utterance is converted to a common 16~kHz sampling rate and standardized to a fixed duration through padding or truncation, ensuring that each model receives inputs of identical shape regardless of the source dataset. The raw-waveform branches (AASIST and Wav2Vec~2.0-Base) consume this normalized signal directly, preserving fine-grained temporal detail, whereas the Whisper-Base branch first transforms it into a log-Mel spectrogram, the representation expected by its encoder. Because the same preprocessing is applied uniformly across all four datasets at evaluation time, any performance differences can be attributed to the models and to domain shift rather than to inconsistent input handling.

\subsubsection{Training Configuration}
\label{subsec:exp_training_config}

All three branches are fine-tuned for binary classification (bona fide vs.\ spoofed) using the Adam optimizer \cite{kingma2015adam}, with early stopping driven by validation performance on the ASVspoof 2019 development set. After structured pruning, the affected Transformer branches are additionally fine-tuned for a small number of epochs so that the retained layers can adjust to the removal of their neighbors, recovering most of the accuracy lost during pruning. Relying on the held-out development set throughout guards against overfitting to the training distribution, which matters especially given the cross-dataset objective of this paper.

\subsubsection{Structured Pruning Implementation}
\label{subsec:exp_pruning_config}

Pruning is custom-implemented rather than taken from a standard library, and operates at the granularity of entire Transformer encoder layers, scoring each layer by the normalized $L_2$-norm of Eq.~\eqref{eq:importance}.

Based on this ranking, Wav2Vec~2.0 retained only \textbf{3 of its 12} Transformer encoder layers, while Whisper retained only \textbf{2 of its 6}; all remaining layers were permanently removed. The number of layers to retain was selected through a validation-guided sweep: for each model, encoder layers were removed in ascending order of importance until validation performance on ASVspoof 2019 began to degrade. Wav2Vec~2.0, with its larger and more redundant encoder (approximately 95M parameters), tolerated the removal of more layers before accuracy loss became noticeable, whereas Whisper exhibited earlier sensitivity to pruning, plausibly because of its multi-task pretraining objective, and thus retained a comparatively larger fraction of its layers.

Table~\ref{tab:pruning} summarizes the effect of this pruning. Removing the majority of the Transformer encoder layers reduces the uncompressed ensemble from 826.0~MB to 430.72~MB in FP32, a 48\% reduction, before any quantization is applied. In this validation-guided sweep on the ASVspoof~2019 development set, accuracy did not vary substantially across the tested configurations, suggesting that the removed layers were largely redundant for the binary anti-spoofing task. The most aggressive configuration that preserved performance was therefore selected, maximizing compression at negligible cost to accuracy.

\begin{table}[htbp]
\centering
\caption[Effect of Structured Pruning on the Ensemble.]{Effect of Structured Pruning on the Ensemble (before vs.\ after). Sizes are reported in FP32; AASIST is left unpruned.}
\label{tab:pruning}
\begin{tabular}{lcc}
\toprule
\textbf{Item} & \textbf{Before Pruning} & \textbf{After Pruning} \\
\midrule
Wav2Vec~2.0 encoder layers & 12 & 3 \\
Whisper encoder layers      & 6  & 2 \\
AASIST                      & not pruned & not pruned \\
Ensemble size (FP32)       & 826.0~MB & 430.72~MB \\
\bottomrule
\end{tabular}
\end{table}

\subsubsection{Hardware and Quantization Settings}
\label{subsec:exp_hardware_quant}

All model training, pruning, and quantization were carried out in a development environment equipped with an \textbf{NVIDIA GeForce RTX 3090} (24~GB VRAM) and an \textbf{Intel Core i7-14700} CPU with \textbf{32~GB of RAM}. FP32 training and evaluation used CUDA acceleration on the GPU. Following the custom structured pruning, post-training quantization was applied: the compact AASIST branch was quantized to INT8 using PyTorch's quantization utilities, while a custom INT4 implementation (with bit-packing) was used for the two Transformer branches (Wav2Vec~2.0 and Whisper).

\subsection{Baseline Systems for Comparison}
\label{sec:exp_baselines}

To contextualize the performance and efficiency of the proposed system, it is comprehensively evaluated against eight reference systems: six established baselines drawn from the literature, together with the two Transformer branches of the ensemble evaluated in isolation. To ensure a like-for-like comparison, every baseline was reproduced from its publicly released implementation, trained on the same ASVspoof~2019 training set, and then evaluated on all four datasets under the same preprocessing and the same fixed decision threshold as the proposed system; no externally reported numbers are reused.  These baselines are strategically selected to represent a wide spectrum of architectural paradigms, feature extraction methods, and model footprints:

\begin{itemize}
\item \textbf{AASIST \cite{jung2022aasist}:} The primary task-specific, extreme-lightweight baseline.

    \item \textbf{Wav2Vec~2.0 \cite{baevski2020wav2vec2}:} The self-supervised branch of the proposed ensemble, evaluated in isolation with the same LCNN classification head and training protocol used inside the ensemble (Section~\ref{sec:meth_models}).

    \item \textbf{Whisper \cite{radford2023robust}:} The weakly supervised branch of the proposed ensemble, likewise evaluated in isolation under the same head and protocol. Together with the AASIST entry, these allow the contribution of every constituent model to be separated from that of the fusion itself.

    \item \textbf{LFCC-LCNN \cite{lavrentyeva2019am}:} A classical baseline pairing cepstral features with a light convolutional network.

    \item \textbf{RawNet2 \cite{tak2021end}:} An end-to-end architecture operating directly on raw waveforms, representing single-model raw-waveform modeling.

    \item \textbf{Speech-Forensics TEST Network \cite{speechforensics}:} A forensics-oriented architecture combining LSTM and Transformer modules, included as a mid-sized reference point. Because the original network performs frame-level temporal localization, it is adapted here to utterance-level detection by applying masked mean pooling over its multi-scale backbone features, followed by a lightweight binary classification head that emits a single spoof probability.

    \item \textbf{XLS-R-SLS \cite{zhang2024sls}:} A heavyweight foundation-model detector coupling a Wav2Vec~2.0-XLS-R \cite{babu2022xlsr} backbone with a Sensitive Layer Selection (SLS) classifier.

    \item \textbf{WavLM-Large \cite{chen2022wavlm}:} The largest foundation-model baseline considered here. As WavLM is a representation model rather than a detector, it is adapted to anti-spoofing by attaching a lightweight binary classification head on top of its pooled encoder features, which is then fine-tuned on ASVspoof~2019 while the backbone is adapted to the detection task.
\end{itemize}

Collectively, this selection spans nearly three orders of magnitude in model size, from the compact AASIST to the GB-scale WavLM-Large, so that the proposed system is measured not against a single class of competitor but against the full range of accuracy--efficiency trade-offs that a practitioner might realistically consider.

\subsection{Evaluation Metrics}
\label{sec:exp_metrics}

Detection performance is reported with five metrics. Accuracy, Precision, Recall, and the F1-score are \emph{threshold-dependent}: they are computed at the fixed decision threshold from the counts of true positives (TP), true negatives (TN), false positives (FP), and false negatives (FN), with the spoofed class treated as the positive class throughout. They therefore describe the system's behavior at the single operating point a deployed detector would actually use in the absence of any target-domain calibration.

Because the optimal threshold for an unseen target domain is generally unknown, the fifth metric is \emph{threshold-independent}. The \textbf{Equal Error Rate (EER)} is defined from the false acceptance rate (FAR), the fraction of bona fide utterances wrongly flagged as spoofed, and the false rejection rate (FRR), the fraction of spoofed utterances wrongly classified as bona fide,
\begin{equation}
\begin{aligned}
\mathrm{FAR}(\tau) &= \frac{FP(\tau)}{FP(\tau) + TN(\tau)}, \\[2pt]
\mathrm{FRR}(\tau) &= \frac{FN(\tau)}{TP(\tau) + FN(\tau)}.
\end{aligned}
\end{equation}
As $\tau$ increases the FAR decreases while the FRR increases; the EER is the error rate at the operating point $\tau^\ast$ at which the two coincide,
\begin{equation}
\begin{aligned}
\tau^\ast &= \arg\min_{\tau} \bigl\lvert \mathrm{FAR}(\tau) - \mathrm{FRR}(\tau) \bigr\rvert, \\[2pt]
\mathrm{EER} &= \frac{\mathrm{FAR}(\tau^\ast) + \mathrm{FRR}(\tau^\ast)}{2}.
\end{aligned}
\end{equation}
A lower EER indicates better separation between the two classes. Since it characterizes the score distribution independently of where the threshold is placed, the EER is the fairest basis for comparison across datasets whose optimal thresholds differ, and is accordingly the primary metric here, as it is in the ASVspoof challenges.

Separately from detection quality, system efficiency is reported as the model's storage footprint in megabytes, measured as the on-disk size of the serialized model used for inference. The same measurement convention is applied uniformly to all baselines and to the proposed system.

%% file: chap06.tex
\section{Results and Analysis}
\label{ch:resultsandanalysis}

\subsection{Overall Cross-Dataset Performance}
\label{sec:res_overall}

Table~\ref{tab:overall_summary} summarizes the accuracy and EER of all systems across the four datasets, together with their averages over the three out-of-domain corpora. Requiring only 54~MB of storage, the proposed method attains the lowest out-of-domain average EER among all evaluated systems (24.78\%), surpassing even the much larger WavLM-Large (34.81\%).

\begin{table*}[t]
\centering
\caption{Overall cross-dataset comparison, with baselines ordered by size. Each cell reports Accuracy / EER (\%); the last column averages over the three out-of-domain corpora (DSD, In-the-Wild, and Fake-or-Real). In each performance column, bold marks the best result and underline the second best. Model size is listed for reference and is not ranked.}
\label{tab:overall_summary}
\resizebox{\textwidth}{!}{
\begin{tabular}{lcccccc}
\toprule
\textbf{Model} & \textbf{Size (MB)} & \textbf{ASVspoof 2019} & \textbf{DSD Corpus} & \textbf{In-the-Wild} & \textbf{Fake-or-Real} & \textbf{OOD Avg.} \\
\midrule
AASIST \cite{jung2022aasist}            & 3.7    & \textbf{98.59} / \underline{1.39}  & \underline{66.01} / \underline{33.70} & 46.10 / 43.55 & 74.73 / 27.85 & 62.28 / 35.03 \\
LFCC-LCNN \cite{lavrentyeva2019am}      & 17     & 64.45 / 20.61 & 58.16 / 42.32 & 57.30 / 50.71 & 76.88 / 21.16 & 64.11 / 38.06 \\
RawNet2 \cite{tak2021end}               & 67     & 80.67 / 12.02 & 60.71 / 39.79 & 65.88 / 43.98 & 53.30 / 42.80 & 59.96 / 42.19 \\
Speech-Forensics \cite{speechforensics} & 105    & 95.94 / 2.38  & 60.04 / 40.48 & 39.21 / 39.17 & 66.09 / 23.12 & 55.11 / 34.26 \\
Whisper \cite{radford2023robust}        & 400.1  & 89.45 / 11.75 & 56.07 / 42.39 & 42.17 / 40.86 & \underline{78.01} / 19.82 & 58.75 / 34.36 \\
Wav2Vec2 \cite{baevski2020wav2vec2}     & 422.2  & 90.53 / 26.92 & 51.69 / 37.23 & 38.05 / 41.61 & 54.98 / 35.01 & 48.24 / 37.95 \\
XLS-R-SLS \cite{zhang2024sls}  & 1{,}300 & 88.74 / 16.75 & 54.02 / 44.40 & \underline{66.38} / \underline{32.25} & \textbf{85.15} / \underline{13.36} & \underline{68.52} / \underline{30.00} \\
WavLM-Large \cite{chen2022wavlm}        & 3{,}600 & 84.07 / 8.88  & 63.96 / 36.51 & \textbf{77.42} / \textbf{30.29} & 58.90 / 37.62 & 66.76 / 34.81 \\
\midrule
\textbf{Proposed}                & 54 & \underline{97.57} / \textbf{1.37} & \textbf{72.85} / \textbf{24.48} & 63.05 / 36.80 & 77.06 / \textbf{13.06} & \textbf{70.99} / \textbf{24.78} \\
\bottomrule
\end{tabular}
}
\end{table*}

Two observations stand out. First, on the standard ASVspoof~2019 benchmark, the proposed method attains the lowest EER of 1.37\%, on par with AASIST (1.39\%), indicating that the compression pipeline does not compromise in-domain detection capability. Second, on the DSD Corpus it outperforms every baseline, including WavLM-Large, showing that an ensemble of architecturally diverse models transfers effectively to unseen synthesizers.

Across the baselines, which span nearly three orders of magnitude in size, performance does not increase monotonically with size: the smallest model (AASIST) is highly competitive in-domain but brittle across datasets, whereas the largest (WavLM-Large) is strong on In-the-Wild yet comparatively weak on the DSD Corpus. The proposed 54~MB system sits near the lower end of this size range while achieving the most consistent performance across all four datasets, the efficiency argument developed in Section~\ref{sec:res_efficiency}.

\subsection{Per-Dataset Detailed Analysis}
\label{sec:res_per_dataset}

\subsubsection{ASVspoof 2019}
\label{subsec:res_asvspoof}

Table~\ref{tab:res_asvspoof} reports the full set of metrics on ASVspoof~2019, where the proposed method reaches 97.57\% accuracy and an F1 of 98.63\%. Its EER of 1.37\% not only matches the purpose-built AASIST but substantially exceeds both foundation-model baselines (XLS-R-SLS 16.75\%, WavLM-Large 8.88\%), indicating that the compression pipeline preserves the cues most relevant to the synthesis attacks represented in this benchmark.

\begin{table}[htbp]
\centering
\caption{Performance on ASVspoof~2019 (\%). In each column, bold marks the best result and underline the second best.}
\label{tab:res_asvspoof}
\footnotesize
\begin{tabular}{lccccc}
\toprule
\textbf{Model} & \textbf{Acc} & \textbf{EER} & \textbf{Precision} & \textbf{Recall} & \textbf{F1} \\
\midrule
AASIST            & \textbf{98.59} & \underline{1.39}  & 99.84  & \underline{98.58} & \textbf{99.21} \\
Wav2Vec2          & 90.53 & 26.92 & 90.85  & \textbf{99.45} & 94.96 \\
Whisper           & 89.45 & 11.75 & 98.20  & 89.88 & 93.86 \\
LFCC-LCNN         & 64.45 & 20.61 & 99.66  & 60.57 & 75.34 \\
RawNet2           & 80.67 & 12.02 & 99.59  & 78.77 & 87.97 \\
Speech-Forensics  & 95.94 & 2.38  & 99.83  & 95.64 & 97.69 \\
XLS-R-SLS         & 88.74 & 16.75 & 96.66  & 90.57 & 93.52 \\
WavLM-Large       & 84.07 & 8.88  & \textbf{100.00} & 82.23 & 90.25 \\
\midrule
\textbf{Proposed} & \underline{97.57} & \textbf{1.37}  & \underline{99.94}  & 97.35 & \underline{98.63} \\
\bottomrule
\end{tabular}
\end{table}

\subsubsection{DSD Corpus}
\label{subsec:res_dsd}

On the DSD Corpus (Table~\ref{tab:res_dsd}), the proposed method achieves the best Accuracy, EER, and F1-score. Its EER of 24.48\% surpasses the next-best baseline (AASIST at 33.70\%) by over 9 percentage points, and even the heavyweight WavLM-Large trails at 36.51\%. The F1-score of 74.63\% is far higher than those of the foundation-model baselines, which suffer from precision--recall imbalance in this cross-domain setting. This is arguably one of the most important results of the study: the DSD Corpus contains synthetic speech from synthesizers unseen during training, so a clear lead over both the lightweight detectors and the GB-scale foundation models provides evidence that, in this evaluated setting, architectural diversity may contribute more effectively to generalization on novel synthesizers than sheer pretraining scale.

\begin{table}[htbp]
\centering
\caption{Performance on the DSD Corpus (\%). In each column, bold marks the best result and underline the second best.}
\label{tab:res_dsd}
\footnotesize
\begin{tabular}{lccccc}
\toprule
\textbf{Model} & \textbf{Acc} & \textbf{EER} & \textbf{Precision} & \textbf{Recall} & \textbf{F1} \\
\midrule
AASIST            & \underline{66.01} & \underline{33.70} & 60.91 & \underline{86.66} & \underline{71.54} \\
Wav2Vec2          & 51.69 & 37.23 & 50.51 & \textbf{99.25} & 66.95 \\
Whisper           & 56.07 & 42.39 & 54.01 & 73.41 & 62.23 \\
LFCC-LCNN         & 58.16 & 42.32 & 73.85 & 23.44 & 35.59 \\
RawNet2           & 60.71 & 39.79 & \underline{86.45} & 24.08 & 37.67 \\
Speech-Forensics  & 60.04 & 40.48 & 56.47 & 82.66 & 67.10 \\
XLS-R-SLS         & 54.02 & 44.40 & 55.22 & 35.60 & 43.29 \\
WavLM-Large       & 63.96 & 36.51 & \textbf{92.08} & 29.43 & 44.61 \\
\midrule
\textbf{Proposed} & \textbf{72.85} & \textbf{24.48} & 69.18 & 81.02 & \textbf{74.63} \\
\bottomrule
\end{tabular}
\end{table}

\subsubsection{In-the-Wild}
\label{subsec:res_itw}

The In-the-Wild dataset (Table~\ref{tab:res_itw}) represents the most challenging cross-domain condition, containing noisy real-world recordings with diverse acoustic disturbances. Here the heavyweight WavLM-Large achieves the strongest results (EER 30.29\%, Acc 77.42\%), reflecting the benefit of large-scale pretraining for handling unseen channel and recording variability. The proposed method attains an EER of 36.80\%, the third-lowest among all systems, behind only the two GB-scale foundation models and ahead of every compact detector. Despite its 54~MB footprint, the ensemble therefore substantially narrows the gap to foundation-model robustness under extreme distribution shift, although a residual gap to the largest models remains. Its threshold-dependent metrics on this set are nonetheless modest while its EER, a threshold-independent measure of class separability, ranks third: the scores still separate genuine from spoofed speech fairly well, and the weaker accuracy and F1 stem mainly from the fixed decision threshold being a poor fit for this heavily shifted distribution rather than from a loss of discriminative power.

\begin{table}[htbp]
\centering
\caption{Performance on In-the-Wild (\%). In each column, bold marks the best result and underline the second best.}
\label{tab:res_itw}
\footnotesize
\begin{tabular}{lccccc}
\toprule
\textbf{Model} & \textbf{Acc} & \textbf{EER} & \textbf{Precision} & \textbf{Recall} & \textbf{F1} \\
\midrule
AASIST            & 46.10 & 43.55 & 40.60 & 96.87 & \textbf{57.21} \\
Wav2Vec2          & 38.05 & 41.61 & 37.50 & \underline{99.75} & 54.50 \\
Whisper           & 42.17 & 40.86 & 38.87 & 96.79 & 55.46 \\
LFCC-LCNN         & 57.30 & 50.71 & 35.44 & 18.01 & 23.88 \\
RawNet2           & 65.88 & 43.98 & \underline{65.51} & 17.50 & 27.62 \\
Speech-Forensics  & 39.21 & 39.17 & 37.96 & \textbf{99.92} & 55.02 \\
XLS-R-SLS         & \underline{66.38} & \underline{32.25} & 62.03 & 24.85 & 35.49 \\
WavLM-Large       & \textbf{77.42} & \textbf{30.29} & \textbf{99.36} & 39.56 & 56.59 \\
\midrule
\textbf{Proposed} & 63.05 & 36.80 & 53.72 & 60.81 & \underline{57.05} \\
\bottomrule
\end{tabular}
\end{table}

\subsubsection{Fake-or-Real}
\label{subsec:res_for}

On Fake-or-Real (Table~\ref{tab:res_for}), the proposed method attains the lowest EER (13.06\%), edging out XLS-R-SLS (13.36\%), while ranking third in accuracy (77.06\%) behind XLS-R-SLS (85.15\%) and Whisper (78.01\%). Notably, the proposed method achieves a recall-oriented profile (precision/recall of 70.44\%/99.96\%), detecting nearly all spoofed utterances at moderate precision, whereas WavLM-Large exhibits perfect precision (100\%) but very low recall (24.77\%), indicating a heavy bias toward predicting the bona fide class. The proposed system's combination of the lowest EER with a near-perfect recall (99.96\%) is desirable for security-oriented screening scenarios, where missing a spoofed utterance may be more harmful than requesting additional verification for genuine speech.

\begin{table}[htbp]
\centering
\caption{Performance on Fake-or-Real (\%). In each column, bold marks the best result and underline the second best; where two systems tie for the best value, both are bold and no second best is marked.}
\label{tab:res_for}
\footnotesize
\begin{tabular}{lccccc}
\toprule
\textbf{Model} & \textbf{Acc} & \textbf{EER} & \textbf{Precision} & \textbf{Recall} & \textbf{F1} \\
\midrule
AASIST            & 74.73 & 27.85 & 68.38 & \textbf{100.00} & 81.22 \\
Wav2Vec2          & 54.98 & 35.01 & 54.89 & 98.70 & 70.55 \\
Whisper           & \underline{78.01} & 19.82 & 76.01 & 87.30 & 81.26 \\
LFCC-LCNN         & 76.88 & 21.16 & \textbf{100.00} & 57.68 & 73.16 \\
RawNet2           & 53.30 & 42.80 & 96.49 & 15.06 & 26.06 \\
Speech-Forensics  & 66.09 & 23.12 & 61.73 & 99.79 & 76.28 \\
XLS-R-SLS         & \textbf{85.15} & \underline{13.36} & 91.29 & 80.51 & \textbf{85.56} \\
WavLM-Large       & 58.90 & 37.62 & \textbf{100.00} & 24.77 & 39.70 \\
\midrule
\textbf{Proposed} & 77.06 & \textbf{13.06} & 70.44 & \underline{99.96} & \underline{82.64} \\
\bottomrule
\end{tabular}
\end{table}

\subsection{Model Size Versus Performance Efficiency}
\label{sec:res_efficiency}

Because ASVspoof~2019 is the in-domain training source, the averages in Table~\ref{tab:overall_summary} deliberately exclude it and cover only the three out-of-domain corpora, so that the comparison reflects generalization rather than in-domain fit. Under this stricter measure the proposed system attains both the lowest EER (24.78\%) and the highest accuracy (70.99\%) among all evaluated models, ahead of XLS-R-SLS (30.00\%) and WavLM-Large (34.81\%), while using only 54~MB of storage. Compared with the uncompressed ensemble footprint of 826.0~MB, the compression pipeline achieves a 93\% size reduction, and this size--performance trade-off supports the central design choice of this paper: that an equal-weight ensemble of architecturally diverse models, combined with aggressive compression, can deliver robustness competitive with GB-scale foundation models on resource-constrained devices.

Among the baselines, a compact footprint proves hard to combine with a low average EER: the three smallest baselines all trail the proposed system by a wide margin, while the strongest baseline on average accuracy is the GB-scale XLS-R-SLS. The proposed system breaks this pattern, pairing a footprint smaller than RawNet2, Speech-Forensics, and both foundation models with the best average EER and accuracy overall.

\begin{figure}[t]
\centering
\begin{tikzpicture}
\pgfplotsset{
  every axis/.append style={
    width=0.80\columnwidth, height=5.2cm,
    ylabel near ticks,
    symbolic x coords={AASIST,LFCC-LCNN,Proposed,RawNet2,Speech-Forensics,Whisper,Wav2Vec2,XLS-R-SLS,WavLM-Large},
    enlarge x limits=0.07,
    ybar,
    bar width=6pt,
  }
}
\begin{axis}[
  ymin=0, ymax=3.75,
  ytick={0.1,1.1,2.1,3.1},
  yticklabels={$10^{0}$,$10^{1}$,$10^{2}$,$10^{3}$},
  ylabel={Model size (MB)},
  ylabel style={font=\footnotesize},
  yticklabel style={font=\scriptsize},
  axis y line*=left, axis x line*=bottom,
  xtick=data,
  x tick label style={rotate=40, anchor=east, font=\scriptsize},
  bar shift=-3pt,
  legend style={at={(0.5,1.03)}, anchor=south, legend columns=2, font=\scriptsize, draw=none, fill=none,
    legend image code/.code={\draw[#1] (0cm,-0.09cm) rectangle (0.26cm,0.17cm);},
    /tikz/every even column/.append style={column sep=8pt}},
]
\addplot[fill=black!18, draw=black!55] coordinates {
  (AASIST,0.37) (LFCC-LCNN,1.17) (Proposed,1.54) (RawNet2,1.67)
  (Speech-Forensics,2.105) (Whisper,2.4001) (Wav2Vec2,2.4222)
  (XLS-R-SLS,3.13) (WavLM-Large,3.36)};
\addlegendentry{Model size}
\addlegendimage{fill=black!70, draw=black}
\addlegendentry{Metrics ranked first}
\end{axis}
\begin{axis}[
  ymin=0, ymax=7,
  ytick={0,2,4,6},
  ylabel={Metrics ranked first},
  ylabel style={font=\footnotesize},
  yticklabel style={font=\scriptsize},
  axis y line*=right, axis x line=none,
  bar shift=3pt,
]
\addplot[fill=black!70, draw=black] coordinates {
  (AASIST,1) (LFCC-LCNN,0) (Proposed,6) (RawNet2,0)
  (Speech-Forensics,0) (Whisper,0) (Wav2Vec2,0)
  (XLS-R-SLS,1) (WavLM-Large,2)};
\end{axis}
\end{tikzpicture}
\caption{Model size against detection quality, with systems ordered by size. The left axis (light bars) is the serialized model size, drawn on a decade-stacked scale: successive powers of ten are equally spaced, while within each decade the position is linear in the size, so that, for example, 400~MB sits four tenths of the way from $10^{2}$ to $10^{3}$; the right axis (dark bars) counts how often each system ranks first across the ten performance columns of Table~\ref{tab:overall_summary} (Accuracy and EER on each of the four datasets and on the out-of-domain average). The two axes carry different units, so only within-series comparisons across systems are meaningful.}
\label{fig:size_vs_top2}
\end{figure}
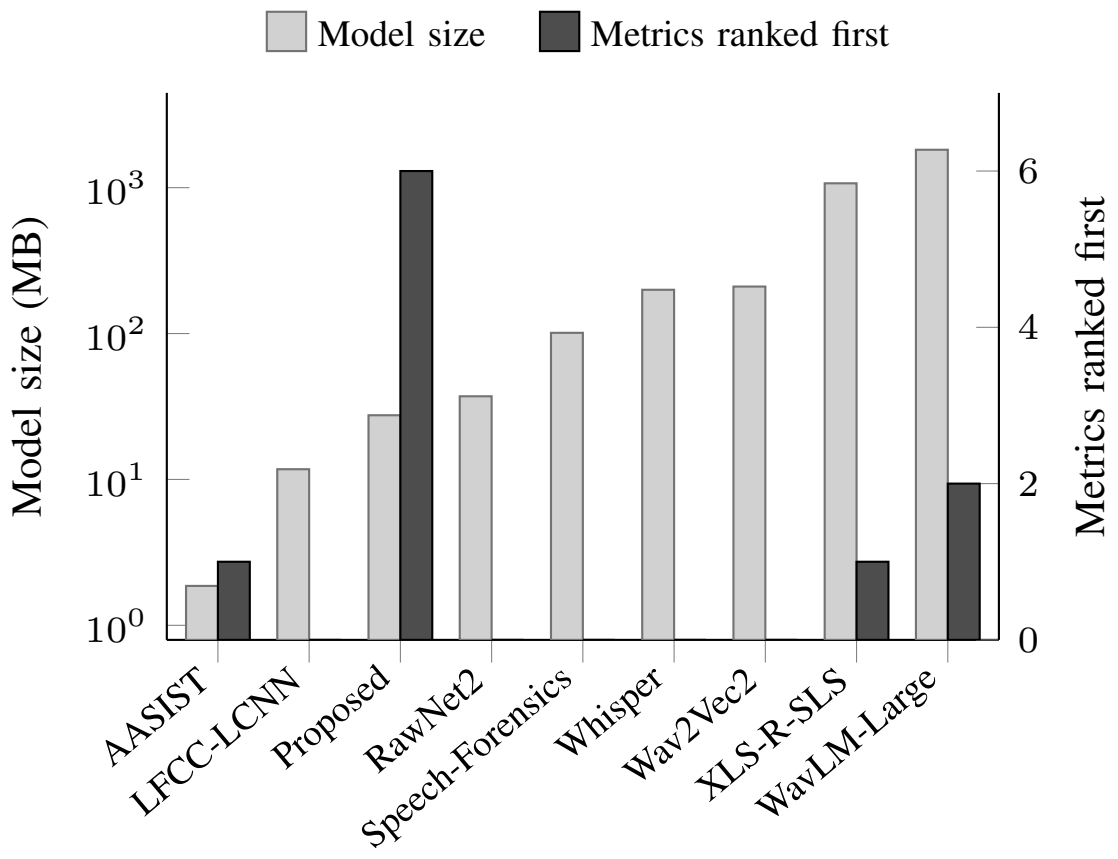

Fig.~\ref{fig:size_vs_top2} makes the absence of a size--performance relationship explicit. Counting, over the ten performance columns of Table~\ref{tab:overall_summary}, how often each system ranks first, the proposed 54~MB ensemble takes 6 of the ten, while the 3{,}600~MB WavLM-Large takes 2 and the 1{,}300~MB XLS-R-SLS and the 3.7~MB AASIST one each; the remaining five systems, spanning 17~MB to 422~MB, take none. Across nearly three orders of magnitude of storage, the count does not grow with size.

Beyond raw storage, the representation itself is integer-friendly: the AASIST branch is held in INT8, which is directly executable by the integer arithmetic units of commodity CPUs and mobile neural processing units (NPUs), while for the two INT4 Transformer branches the benefit is confined to storage, since their packed weights are unpacked once at load time rather than operated on in packed form. A 54~MB serialized model is small relative to the storage available on commodity smartphones, whereas the GB-scale foundation-model baselines would claim a prohibitive share of that budget. These observations concern storage feasibility only.

\subsection{Ablation Study: Effect of the Quantization Scheme}
\label{sec:res_ablation_quant}

To justify the proposed quantization design, in which the AASIST branch is held in INT8 and the two Transformer branches in INT4, this section compares it against two uniform-precision alternatives applied to all three branches: uniform INT8 and uniform FP8 (Table~\ref{tab:ablation_quant}). To isolate the effect of the quantization scheme on sensitivity to \emph{synthesis artifacts}, the comparison covers the in-domain benchmark and the two cross-synthesizer corpora; the channel-shifted In-the-Wild condition, which stresses robustness to recording and transmission conditions rather than synthesis artifacts, is excluded.

\begin{table}[htbp]
\centering
\caption{Effect of the quantization scheme. Each cell reports Accuracy / EER (\%); the pruned FP32 ensemble (430.72~MB) is the size reference. In each performance column, bold marks the best result and underline the second best.}
\label{tab:ablation_quant}
\footnotesize
\resizebox{\columnwidth}{!}{
\begin{tabular}{lcccc}
\toprule
\textbf{Quantization Scheme} & \textbf{Size (MB)} & \textbf{ASVspoof 2019} & \textbf{DSD Corpus} & \textbf{Fake-or-Real} \\
\midrule
Uniform INT8            & 107.94 & \underline{96.65} / \underline{1.39} & \textbf{73.73} / \underline{27.13} & \underline{78.10} / 28.10 \\
Uniform FP8             & 110.27 & 90.10 / 3.25 & 68.11 / 33.61 & \textbf{81.35} / \underline{21.80} \\
\midrule
\textbf{Proposed} & 54.01 & \textbf{97.57} / \textbf{1.37} & \underline{72.85} / \textbf{24.48} & 77.06 / \textbf{13.06} \\
\bottomrule
\end{tabular}
}
\end{table}

Two trends stand out. First, despite being about half the size of the uniform INT8 and FP8 configurations, the proposed scheme attains the \emph{lowest EER on all three datasets} (1.37\%, 24.48\%, and 13.06\%), so compressing the redundant Transformer branches to INT4 does not sacrifice discriminative performance relative to uniform INT8. Second, uniform FP8 is the weakest configuration on two of the three datasets: it is the largest of the three quantized models yet yields the worst EER on both ASVspoof~2019 (3.25\%) and the DSD Corpus (33.61\%), indicating that an 8-bit floating-point representation is poorly matched to this task. Together these observations support allocating INT8 to the small, precision-critical AASIST branch and INT4 to the large, redundant Transformer branches: the resulting model is simultaneously the smallest and, in terms of EER, the most accurate among the schemes evaluated. Because In-the-Wild is excluded here, this conclusion should be read as applying to the in-domain and cross-synthesizer settings.

To further evaluate the impact of the compression pipeline, Table~\ref{tab:compression_comparison} compares the performance of the uncompressed FP32 ensemble against the final compressed (pruned and quantized) system across all four datasets.

\begin{table}[htbp]
\centering
\caption{Uncompressed FP32 ensemble (826.0~MB) versus the deployed compressed system (54~MB). Each cell reports Accuracy / EER (\%).}
\label{tab:compression_comparison}
\footnotesize
\resizebox{\columnwidth}{!}{
\begin{tabular}{lccc}
\toprule
\textbf{Dataset} & \textbf{FP32 Ensemble} & \textbf{Compressed Ensemble} & \textbf{Difference} \\
\midrule
ASVspoof 2019    & 99.23 / 1.13  & 97.57 / 1.37  & $-1.66$ / $+0.24$ \\
DSD Corpus       & 63.89 / 30.33 & 72.85 / 24.48 & $+8.96$ / $-5.85$ \\
In-the-Wild      & 41.86 / 40.31 & 63.05 / 36.80 & $+21.19$ / $-3.51$ \\
Fake-or-Real     & 74.78 / 16.41 & 77.06 / 13.06 & $+2.28$ / $-3.35$ \\
\bottomrule
\end{tabular}
}
\end{table}

The compressed ensemble generalizes better than its uncompressed FP32 counterpart on all three out-of-domain corpora, at the cost of 1.66 percentage points of in-domain accuracy. A plausible explanation for this counter-intuitive result is the regularization effect of pruning and quantization: the uncompressed ensemble, with its full parameter capacity, appears to overfit the ASVspoof~2019 training domain, reaching near-perfect in-domain accuracy (99.23\%) at the cost of transferability, whereas removing the majority of the Transformer layers and reducing weight precision forces the model to rely on more general features rather than memorizing domain-specific patterns. This is consistent with observations in the pruning and quantization literature that capacity reduction can act as implicit regularization, improving out-of-distribution robustness by preventing a model from exploiting spurious correlations present only in the training distribution \cite{frankle2019lottery}.

\subsection{Ablation Study: Ensemble Configuration}
\label{sec:res_ablation_models}

To test whether all three branches are needed, this section compares the proposed ensemble against the three single-model baselines and all pairwise combinations (Table~\ref{tab:ablation_models}). The single models and the pairs are evaluated in FP32 using the original pretrained checkpoints, whereas the three-model entry is the proposed system in its deployed, compressed form.

\begin{table*}[t]
\centering
\caption{Effect of ensemble configuration. Each cell reports Accuracy / EER (\%). Single models and pairwise ensembles are evaluated in FP32; the three-model entry is the deployed compressed system. The last column averages over the three out-of-domain corpora. In each performance column, bold marks the best result and underline the second best.}
\label{tab:ablation_models}
\resizebox{\textwidth}{!}{
\begin{tabular}{lccccc}
\toprule
\textbf{Configuration} & \textbf{ASVspoof 2019} & \textbf{DSD Corpus} & \textbf{In-the-Wild} & \textbf{Fake-or-Real} & \textbf{OOD Avg.} \\
\midrule
\multicolumn{6}{l}{\textit{Single Models}} \\
\quad AASIST                 & 98.59 / 1.39 & 66.01 / 33.70 & 46.10 / 43.55 & 74.73 / 27.85 & 62.28 / 35.03 \\
\quad Wav2Vec2               & 90.53 / 26.92 & 51.69 / 37.23 & 38.05 / 41.61 & 54.98 / 35.01 & 48.24 / 37.95 \\
\quad Whisper                & 89.45 / 11.75 & 56.07 / 42.39 & 42.17 / 40.86 & \textbf{78.01} / 19.82 & 58.75 / 34.36 \\
\midrule
\multicolumn{6}{l}{\textit{Pairwise Ensembles (Equal Weight)}} \\
\quad AASIST + Wav2Vec2      & \underline{98.79} / 1.39 & \underline{69.06} / \textbf{22.36} & \underline{46.82} / 41.36 & 74.64 / 24.34 & \underline{63.51} / \underline{29.35} \\
\quad AASIST + Whisper       & \textbf{99.16} / \textbf{1.14} & 67.09 / 31.53 & 44.75 / 41.81 & 76.00 / \underline{17.78} & 62.61 / 30.37 \\
\quad Wav2Vec2 + Whisper     & 94.27 / 9.31 & 56.02 / 40.82 & 39.69 / \underline{36.81} & 70.91 / 18.60 & 55.54 / 32.08 \\
\midrule
\multicolumn{6}{l}{\textit{Three-Model Ensemble (Equal Weight)}} \\
\quad \textbf{AASIST + Wav2Vec2 + Whisper} & 97.57 / \underline{1.37} & \textbf{72.85} / \underline{24.48} & \textbf{63.05} / \textbf{36.80} & \underline{77.06} / \textbf{13.06} & \textbf{70.99} / \textbf{24.78} \\
\bottomrule
\end{tabular}
}
\end{table*}

The results reveal a clear hierarchy of cross-dataset robustness. Among single models, AASIST achieves the best out-of-domain average accuracy (62.28\%) despite being by far the most compact, while the much larger Wav2Vec~2.0 and Whisper models reach only 48.24\% and 58.75\%, respectively; model size alone therefore does not guarantee cross-dataset generalization. The two pairings that include AASIST improve on every single model on both average metrics: AASIST + Wav2Vec~2.0 reaches 63.51\% accuracy at 29.35\% EER, and AASIST + Whisper 62.61\% at 30.37\%. The proposed system, evaluated in the compressed form in which it is deployed, outperforms every simpler configuration on both averages, at 70.99\% accuracy and 24.78\% EER, and its margin is largest on the hardest cross-dataset conditions. Two distinct effects contribute to this margin and should not be conflated: the compression pipeline itself improves out-of-domain performance, as quantified separately in Table~\ref{tab:compression_comparison}, while the ablation reported here establishes the complementary point that no reduced set of branches offers a comparable starting point. No simpler configuration generalizes consistently across all four corpora, which is precisely the property the full ensemble is designed to deliver.

A notable finding is the poor performance of the Wav2Vec~2.0 + Whisper pair (55.54\% accuracy, 32.08\% EER out of domain) despite combining the two largest backbones. This suggests that pairing two large foundation models without a complementary lightweight detector yields redundant rather than diverse representations: every configuration that includes AASIST achieves a higher average accuracy than every configuration that omits it. AASIST's sensitivity to localized spectro-temporal artifacts is thus a necessary ingredient rather than merely a cheap addition, and the full three-branch design is what allows the deployed 54~MB system to pair that artifact-level sensitivity with the broad acoustic coverage of the two pretrained backbones.

\subsection{Discussion}
\label{sec:res_discussion}

Three readings of these results deserve emphasis, each of which in turn points to a direction for future work.

\textbf{The limits of scale.} Neither foundation-model baseline comes close to the proposed system on the DSD Corpus, even though both were pretrained on far more speech. A detector pretrained on a large but ultimately finite corpus can still be blind to artifacts produced by synthesizer families that are under-represented in that corpus, whereas combining heterogeneous architectures hedges against any single such blind spot. Model capacity nonetheless retains an advantage under extreme channel and recording mismatch, where the residual gap on In-the-Wild has not been closed. Closing that gap is the most pressing direction for future work. Data augmentation that simulates real-world degradations such as codec artifacts, reverberation, and additive noise, for example with a method like RawBoost \cite{tak2022rawboost}, or a lightweight domain-adaptation component, could improve robustness without substantially increasing the footprint; replacing one branch with a model pretrained on noisy, in-the-wild audio, or prepending a small front-end denoiser, may also help.

\textbf{Compression as capacity control.} The compressed system is not merely a cheaper approximation of the uncompressed one: it generalizes better out of domain. The most plausible reading is that the large Transformer branches are heavily over-parameterized for binary anti-spoofing, so removing redundant layers and lowering precision trims capacity the task does not require, and with it the opportunity to fit domain-specific detail. Under the evaluated protocol, compression therefore acts as more than a deployment convenience. How far this can be pushed remains open. Distilling the ensemble, or its individual foundation-model branches, into a single smaller student network is a complementary route to compression that could shrink the footprint further while retaining most of the ensemble's accuracy. Replacing the fixed equal-weight fusion with an input-conditioned or confidence-aware weighting mechanism is likewise attractive, though any such mechanism must be weighed against the regularization that appears to make equal-weight fusion robust out of domain.

\textbf{The practical case for edge deployment.} For detecting synthetic speech from both known and unknown synthesizers, the proposed 54~MB system is competitive with, or better than, detectors one to two orders of magnitude larger; only under the most severe channel shift does a gap to the GB-scale baselines remain, and even there it is the strongest of all sub-gigabyte detectors. For an application that must run entirely on a user's device, that is a favorable position on the accuracy--footprint frontier. That claim, however, concerns storage alone. Completing that case would require a systematic study of inference latency, peak memory, and energy consumption on representative mobile hardware, together with hardware-specific execution strategies such as offloading the Transformer branches to a mobile NPU while running AASIST on the CPU, or executing the branches sequentially to bound peak memory.

%% file: chap07.tex
\section{Conclusion}
\label{ch:conclusionandfutureworks}

This paper proposed a lightweight, architecturally diverse ensemble for audio deepfake detection that combines three complementary base models, the task-specific AASIST, the self-supervised Wav2Vec~2.0, and the weakly supervised Whisper encoder, through a simple equal-weight late-fusion strategy. To make the ensemble deployable on resource-constrained devices, a two-stage compression pipeline of layer-level structured pruning followed by quantization reduced its footprint from 826.0~MB in full precision to 54~MB, a 93\% reduction.

Evaluated on four public datasets with all branches fine-tuned solely on ASVspoof~2019, the compressed system attained the lowest average EER over the three out-of-domain corpora (24.78\%) and the highest average accuracy (70.99\%), surpassing foundation-model baselines more than an order of magnitude larger. Two ablations clarify where this comes from: no single model and no pair of models matches the three-branch system across the four corpora, and the compressed ensemble generalizes better out of domain than its uncompressed counterpart, suggesting that trimming capacity the binary anti-spoofing task does not require acts as a form of regularization rather than merely as a deployment convenience. Robustness and efficiency, in other words, need not be at odds.